%% file: main.tex
\documentclass{article}

\usepackage[preprint]{neurips_2026}

\makeatletter
\renewcommand{\@notice}{}
\makeatother

\usepackage[utf8]{inputenc}
\usepackage[T1]{fontenc}
\usepackage{microtype}
\usepackage{amsmath,amssymb}
\usepackage{booktabs}
\usepackage{graphicx}
\usepackage{siunitx}
\usepackage{xcolor}
\usepackage{url}

\title{Compact Models for One-Second Forecasts of Linux Writeback Dynamics}

\author{Tien-Yu Chi \\ UC Berkeley \\ tien-yu.chi@berkeley.edu}

\input{generated_results.tex}

\begin{document}

\maketitle

\begin{abstract}
Buffered writes couple application demand, dirty page-cache accumulation,
background writeback, and writer throttling. We test whether this closed-loop
state can be forecast early enough for a future proactive policy. On one ext4
Local SSD system, we collect 24 separately recorded steady, step, and burst
trajectories at 200\,ms resolution and evaluate offline dirty-memory forecasts one second ahead
from a 25-sample history. Complete trajectories define the frozen split; all
six test trajectories use a burst duration absent from training. Across a
unified comparison of twelve base-size predictors, a 2,069-parameter GRU has
the lowest mean NRMSE (0.3613) and is lower than the compact selective SSM on
all six runs (paired difference $-0.0125$, descriptive 95\% trajectory $t$ interval
$[-0.0186,-0.0064]$); the SSM has the lowest mean MAE (124.98\,MiB). All eleven
CPU-compatible models finish the measured forecast path within 1.744\,ms p95,
below 0.18\% of the one-second horizon. This is a predictability and compute
baseline, not a replacement for Linux writeback control.
\end{abstract}

\section{Introduction}

Buffered writeback sits beneath any application that writes through the Linux
page cache: \texttt{write()} can return after memory is dirtied, while the
kernel persists those bytes later. This path supports conventional logs,
build products, and buffered storage services, and it is increasingly visible
in machine-learning systems. Training checkpoints periodically serialize
model and optimizer state; asynchronous checkpointers stage accelerator state
and overlap storage transfer, turning saves into bursty host-side writes
\citep{checkfreq21,datastates24}. A minibatch data loader is primarily a read
path, but preprocessing, cache construction, and dataset snapshot or
materialization around the loader also write reusable data; \texttt{tf.data}
Snapshot, for example, persists processed pipeline output asynchronously
\citep{tfdatasnapshot20}.

\begin{figure*}[t]
  \centering
  \includegraphics[width=0.98\textwidth]{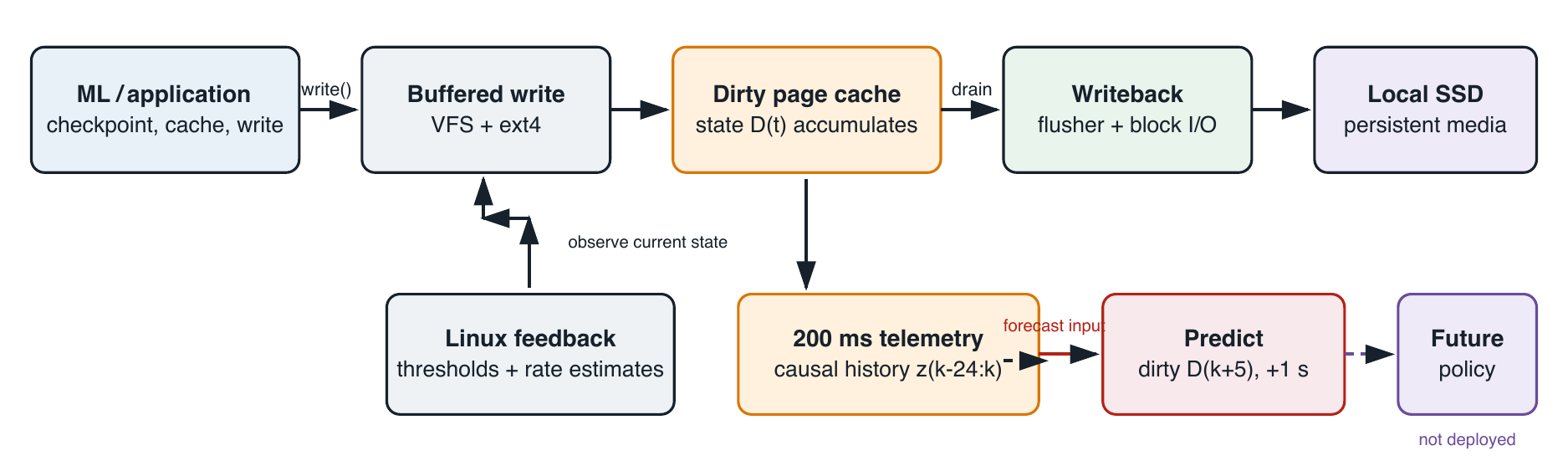}
  \caption{Buffered-write data path and prediction point. Applications dirty
  page-cache memory before background writeback reaches storage. Linux's
  existing feedback acts on current thresholds and rate estimates. We only
  evaluate the dashed observer path: 5\,s of telemetry predicts dirty memory
  1\,s ahead; the depicted proactive policy is future work, not deployed here.}
  \label{fig:path}
\end{figure*}

Figure~\ref{fig:path} locates our prediction point. Dirty memory integrates a
time-varying difference between application dirtying and storage drain.
Existing Linux feedback observes the current state and regulates writers. A
one-second forecast could instead give a future safety-constrained policy time
to shape admission or writeback before a threshold excursion. We ask the
prerequisite question: is the state predictable on a held-out workload pattern,
and is inference cheap enough for the 200\,ms observation loop?

We contribute (i) a documented 24-trajectory collection, fully specified
protocol, and frozen trajectory-level split; (ii) a unified one-second-ahead comparison of twelve
base-size predictors, with complete-trajectory uncertainty and held-out
forecast traces; and (iii) a matched-machine CPU benchmark, including
scheduled inference during write load.

\section{Linux feedback and prediction}

Our host ran Ubuntu Linux \texttt{6.17.0-1022-gcp}. In the corresponding
upstream v6.17 path, \texttt{balance\_dirty\_pages()} computes global and
memory-cgroup dirty thresholds, apportions them to a backing device, wakes
background writeback above its threshold, and otherwise combines dirty
position with adaptive write-bandwidth and recent dirty-rate estimates to
rate-limit or pause the writer~\citep{linux617writeback}. This is a reactive
feedback controller with actuation, not an API that emits a forecast. The
source-level sketch in Appendix~\ref{app:linux} makes the comparison explicit.

A conservation view nevertheless supplies a forecasting baseline,
\begin{equation}
 D_{t+1} \approx D_t + \Delta t
 \bigl(r_{\mathrm{dirty},t}-r_{\mathrm{written},t}\bigr),
 \label{eq:mass-balance}
\end{equation}
where $D_t$ is dirty memory. Our fixed ``kernel-inspired EWMA'' proxy smooths
both observed global rates with a 3\,s time constant and extrapolates
Equation~\ref{eq:mass-balance} for one second. It omits per-device, cgroup,
task, threshold, and actuation state and is neither kernel code nor a faithful
controller replay. All traces already include Linux feedback, so every model
forecasts the resulting closed-loop trajectory.

Prior work models cached-write cost and dirty-state evolution analytically
\citep{cawl23}, simulates the Linux page cache~\citep{do21}, or changes write
buffering to reduce stalls~\citep{awol08}. LinnOS and KML show that small
learned predictors can operate in storage paths~\citep{linnos20,kml22}.
Selective SSMs follow structured sequence models~\citep{s4_22,mamba24}; here
they are compact baselines against a standard GRU~\citep{gru14}, not a claim of
new SSM theory.

\section{Method}

\begin{figure}[t]
  \centering
  \includegraphics[width=\linewidth]{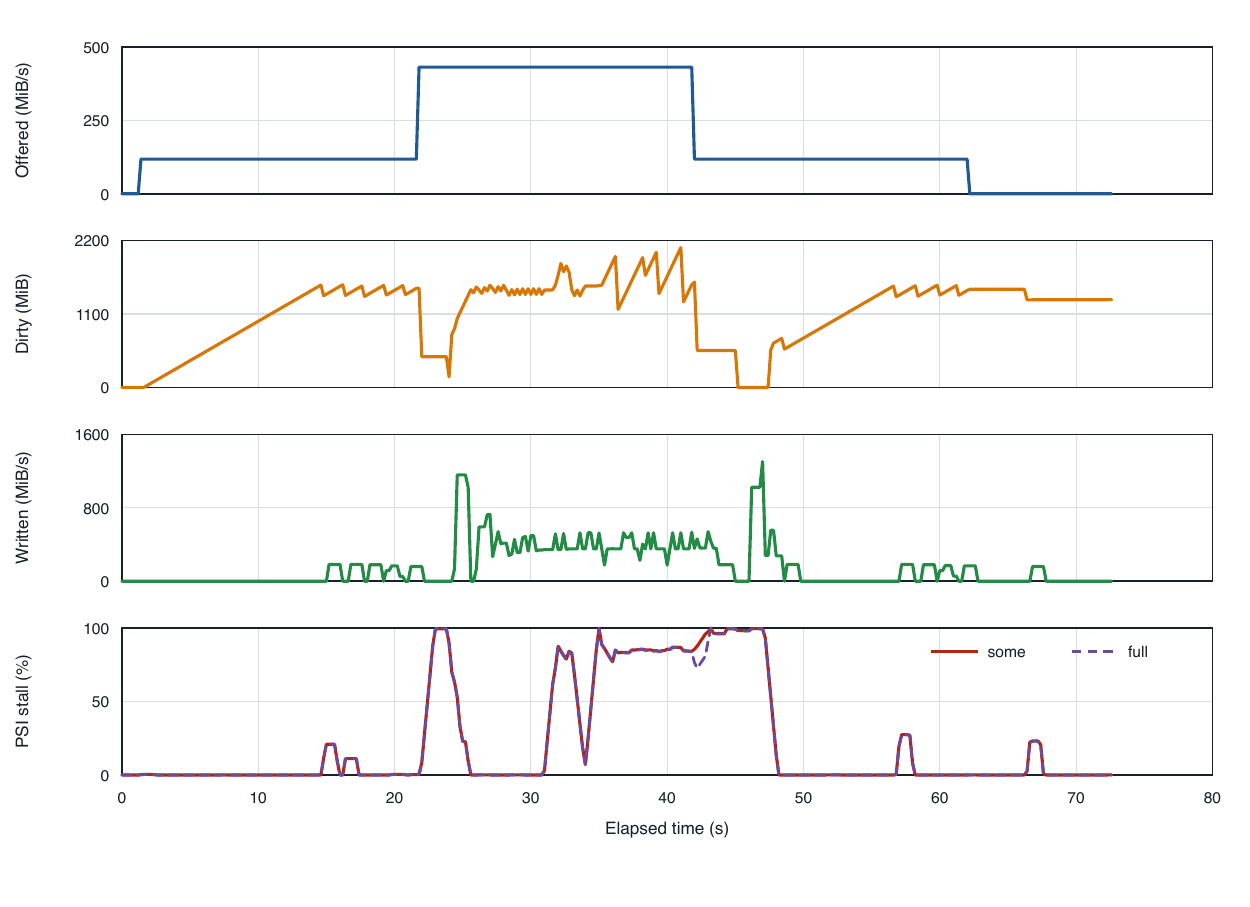}
  \caption{Collected validation step workload (sequential, replicate 2).
  Offered rate changes from 118 to 431 and back to 118\,MiB/s. Dirty memory
  integrates the dirtying--writeback mismatch; PSI records I/O pressure. Rate
  and PSI curves use a trailing one-second mean only for display.}
  \label{fig:dynamics}
\end{figure}

\paragraph{System and workload collection.}
We use a GCP \texttt{n2-standard-4} VM (4 vCPUs, 16\,GiB RAM), one 375\,GB
NVMe Local SSD, and ext4 with \texttt{noatime}. Buffered \texttt{fio}
(\texttt{direct=0}) covers sequential 1\,MiB and random 4\,KiB writes under
steady, low--high--low step, and on/off burst plans. Sequential and random
rates are calibrated separately. We sample \texttt{/proc/vmstat} and PSI
every 200\,ms and retrospectively align fio bandwidth logs. Tracepoint counts
are neither regression inputs nor targets. Appendix~\ref{app:protocol} gives
the exact jobs, rates, sysctls, reset sequence, clocks, alignment rule, and
unrecorded controls. Figure~\ref{fig:dynamics} is a pre-selected validation
run, not a test-selected example.

\paragraph{Frozen prediction protocol.}
Each observation contains dirty and writeback memory, dirtied and written
rates, application write bandwidth, and PSI I/O \texttt{some}/\texttt{full}
stall percentages. For timestamped sample $z_k$,
\begin{equation}
 X_k=[z_{k-24},\ldots,z_k], \qquad y_k=D_{k+5}.
\end{equation}
The 25 samples are called a 5\,s context (4.8\,s first-to-last span), and the
target is five rows ahead (nominally 1.0\,s after the last input). Complete trajectories are
frozen into 14 train (4,705 windows), 4 validation (1,334), and 6 test runs
(2,010). Test contains only long bursts; training contains short bursts but
no long burst. No trajectory crosses a split, and scaling is fit on training
only. The split and every model configuration remain unchanged for this
analysis; experimental chronology is disclosed in Appendix~\ref{app:chronology}.

\paragraph{Models and evaluation.}
The complete suite is persistence; the EWMA proxy; validation-selected ridge
autoregression~\citep{ridge70}; an affine seven-state Kalman predictor
\citep{kalman60}; a stable linear SSM; matched MLP, GRU, LSTM, BiLSTM,
Transformer, and compact selective-SSM networks; and official Mamba-1. The
BiLSTM reads only the completed history window but is not incrementally
streamable. All learned rows use train-only scaling, AdamW, validation early
stopping, and seeds 1--3. Exact configurations and SSM/Mamba equations are in
Appendix~\ref{app:architectures}; larger variants are in
Appendix~\ref{app:scale}.

We compute MAE, train-scale NRMSE, and $R^2$ separately per complete test
trajectory, then macro-average six runs; overlapping windows are not treated
as independent. Table~\ref{tab:all} reports optimization-seed SD, while paired
95\% Student-$t$ intervals use the six trajectories as units. For
forecast-path cost, frozen checkpoints run on a recreated trace VM with the
same CPU and kernel. Batch-one calls use one pinned PyTorch thread, 200
warmups, and 5,000 repetitions and include normalization through
de-normalization, but not telemetry acquisition or actuation.

\section{Results}

\begin{table*}[t]
  \caption{Unified base-size comparison on six held-out long-burst
  trajectories. Learned rows show mean $\pm$ optimization-seed SD; deterministic
  rows have one fit. CPU p95 is the mean normalization-to-forecast p95 on the
  matched one-thread GCP host. Official Mamba required CUDA, so its 0.677\,ms
  A100 latency is not placed in the CPU column.}
  \label{tab:all}
  \centering
  \footnotesize
  \setlength{\tabcolsep}{5.0pt}
  \begin{tabular}{lrrrrr}
    \toprule
    Model & MAE (MiB)$\downarrow$ & NRMSE$\downarrow$ & $R^2\uparrow$ & Params & CPU p95 (ms)$\downarrow$ \\
    \midrule
    Persistence & 146.55 & 0.5449 & 0.5402 & 0 & \PersistenceLatencyMs \\
    Kernel-inspired EWMA & 185.79 & 0.5690 & 0.4938 & 0 & \KernelEWMALatencyMs \\
    Ridge & 162.74 & 0.4389 & 0.6912 & 176 & \textbf{\RidgeLatencyMs} \\
    Causal Kalman & 155.48 & 0.4536 & 0.6687 & 154 & \KalmanLatencyMs \\
    Linear SSM & $156.24{\pm}3.34$ & $0.4575{\pm}0.0046$ & $0.6604{\pm}0.0048$ & 152 & \LinearSSMLatencyMs \\
    MLP & $137.98{\pm}1.89$ & $0.3877{\pm}0.0094$ & $0.7455{\pm}0.0142$ & 1,948 & \MLPLatencyMs \\
    GRU & $125.09{\pm}2.48$ & $\mathbf{0.3613{\pm}0.0065}$ & $\mathbf{0.7734{\pm}0.0110}$ & 2,069 & \GRULatencyMs \\
    LSTM & $132.64{\pm}12.46$ & $0.4018{\pm}0.0088$ & $0.7432{\pm}0.0103$ & 1,963 & \LSTMLatencyMs \\
    BiLSTM & $153.46{\pm}18.28$ & $0.4132{\pm}0.0316$ & $0.7065{\pm}0.0430$ & 2,041 & \BiLSTMLatencyMs \\
    Causal Transformer & $131.18{\pm}14.44$ & $0.3831{\pm}0.0430$ & $0.7388{\pm}0.0786$ & 1,877 & \TransformerLatencyMs \\
    Compact selective SSM & $\mathbf{124.98{\pm}6.08}$ & $0.3738{\pm}0.0154$ & $0.7576{\pm}0.0174$ & 1,969 & \SSMLatencyMs \\
    Official Mamba-1 & $132.82{\pm}4.30$ & $0.3949{\pm}0.0124$ & $0.7343{\pm}0.0145$ & 1,851 & --- \\
    \bottomrule
  \end{tabular}
\end{table*}

Across all twelve models, GRU has the lowest mean NRMSE and highest mean
$R^2$, while compact SSM has a 0.11\,MiB lower mean MAE. After averaging seeds
within each run, GRU NRMSE is lower on all six trajectories: the paired
GRU-minus-SSM difference is $\GRUSSMNRMSEDiff$ (95\% trajectory $t$ interval
$[\GRUSSMNRMSECILow, \GRUSSMNRMSECIHigh]$). Their paired MAE difference is
$\GRUSSMMAEDiff$\,MiB $[\GRUSSMMAECILow, \GRUSSMMAECIHigh]$; this interval
does not distinguish the models by MAE. Sequential runs are harder (GRU
\GRUSeqNRMSE, SSM \SSMSeqNRMSE) than
random runs (\GRURandNRMSE, \SSMRandNRMSE). Appendix~\ref{app:trajectories}
reports every run and plots all six forecast traces without selecting an
interval.

Transformer and MLP follow by NRMSE. GRU's gated recurrent state may preserve
recent accumulation/drain information, but recurrence alone does not explain
the ranking: LSTM, BiLSTM, linear and selective SSMs, and Mamba also propagate state,
while fixed-window MLP and Transformer remain competitive. Identifying the
mechanism requires feature, horizon, and state-update ablations. The EWMA
proxy being worse than persistence does not evaluate Linux control, which uses
richer internal state and actuation.

All eleven CPU-compatible models complete the measured path within
\SSMLatencyMs\,ms p95: below 0.88\% of the 200\,ms issuance period and 0.18\%
of the one-second horizon. Under a repeated 70\,s write plan, one frozen seed
of each model has scheduled GRU and compact-SSM completion p95 of
\GRUScheduledLatencyMs\ and \SSMScheduledLatencyMs\,ms; each missed 0/300
releases. Thus model
compute fits the forecast cadence with more than 997\,ms nominal horizon
remaining at p95; this is not end-to-end deployment readiness. The frozen
parameter-scale check (Appendix~\ref{app:scale}) finds no approximately
2$\times$ variant that beats the base GRU.

\section{Limitations, future work, and conclusion}

The evidence comes from 24 controlled fio trajectories on one VM family, CPU,
kernel, filesystem, and Local SSD. Generalization to real application mixes,
other devices, filesystems, and kernels is unknown. More importantly, frozen
preprocessing nearest-aligns the fio bandwidth channel within 350\,ms; 429 of
2,010 test origins use a later-stamped record (at most 305\,ms). Strict online
input causality is therefore not established. A backward-only join or removal
of this feature requires an unchanged-split rerun. Prediction alone also
provides neither closed-loop benefit nor safety, and latency excludes live
telemetry and action.

The next evaluation should therefore replace or augment fio with distributed
training checkpoint saves, data preprocessing/cache materialization around
loaders, and non-ML workloads, then test transfer across machines. Feature and
horizon ablations, validation-selected trend/net-rate, bounded-slope,
autoregressive, and hybrid physical baselines, and broader or deeper recurrent,
attention, residual, and hierarchical designs should investigate why GRU works;
choices must be frozen using train/validation data before a fresh test
collection. Phase- and threshold-conditioned errors are also needed for
control relevance. A more distant direction is an analogous
predictor for LLM memory tiers. Systems already
move tensors among GPU HBM, host DRAM, and NVMe for training and inference
\citep{zeroinfinity21,g10_23,flexgen23}; forecasting HBM residency or migration
demand could provide lookahead there. This would require GPU-specific signals
and control objectives, not a direct transplant of Linux dirty-page counters.
Within the measured forecast-path boundary, every CPU-compatible model fits
the 200\,ms loop; closed-loop utility and safety remain unevaluated, while GRU
is the strongest current descriptive choice.

\clearpage
\bibliographystyle{plainnat}
\bibliography{references}

\appendix

\section{Linux v6.17 feedback and the EWMA proxy}
\label{app:linux}

The following original pseudocode follows the control flow and variable roles
in upstream Linux v6.17 \texttt{mm/page-writeback.c}; it is a compact sketch,
not copied kernel code.

\begin{verbatim}
limits = dirty_limits(sysctls, memory, wb)
if dirty > limits.background:
    wake_background_writeback(wb)
if dirty <= mean(background, limit):
    return
pos = position_ratio(dirty, limits)
write_bw = smooth(wb_completions, about 3 s)
dirty_rate = recent_wb_dirties()
target = pos * dirty_ratelimit * write_bw
target /= max(dirty_rate, 1)
dirty_ratelimit = bounded_step(target)
task_rate = dirty_ratelimit * pos
sleep_to_enforce(task_rate, max_pause=200 ms)
\end{verbatim}

The real code separately handles global and memory-cgroup domains, adaptive
backing-device shares, freerun and hard limits, task history, and exceptional
paths. Its dirty-rate sample is short-period feedback; the approximately
three-second aging applies to write completions. By contrast, our proxy uses
only each 25-sample public telemetry window:
\begin{equation}
 \widehat D_{k+5}=\max\!\left\{0,D_k+1\,\mathrm{s}\left[
 \operatorname{EWMA}_{3\mathrm{s}}(r_{\mathrm{dirty}})-
 \operatorname{EWMA}_{3\mathrm{s}}(r_{\mathrm{written}})\right]\right\}.
\end{equation}
It has no threshold/setpoint, per-device/cgroup/task state, adaptive share,
nonlinear position feedback, stabilized rate matching, or actuation.

\section{System, workload, and preprocessing protocol}
\label{app:protocol}

\paragraph{Platform.}
The collection protocol provisioned one GCP \texttt{n2-standard-4} VM on
Ubuntu 24.04. Per-run metadata records four Intel Xeon
family-6/model-85/stepping-7 vCPUs (the model string says 2.80\,GHz),
16,764,182,528 bytes of RAM, no swap, one Local NVMe device reported by
\texttt{lsblk} as 375G, and ext4 mounted \texttt{rw,noatime}. It also records
Linux \texttt{6.17.0-1022-gcp \#25}, fio 3.36, trace-cmd 3.2.0, and 4,096-byte
pages. Dirty-page settings were
\texttt{dirty\_background\_ratio=10}, \texttt{dirty\_ratio=20},
\texttt{dirty\_expire\_centisecs=3000}, and
\texttt{dirty\_writeback\_centisecs=500}; both byte thresholds were zero.

\paragraph{Calibration and fio jobs.}
A separate direct-I/O calibration ran sequential then random jobs after one
\texttt{sync}/cache drop. Each used a 5\,s ramp and 30\,s measurement on a
48\,GiB file, \texttt{io\_uring}, queue depth 32, and the same
sequential/random block sizes. Measured bandwidths were 392 and 252\,MiB/s;
the offered levels below are rounded 0.3, 0.7, and 1.1 multiples.

\begin{center}
\small
\begin{tabular}{lrrrll}
\toprule
Access & Low & Mid & High & Block & fio mode \\
\midrule
Sequential & 118 & 274 & 431 & 1\,MiB & \texttt{write} \\
Random & 76 & 177 & 278 & 4\,KiB & \texttt{randwrite} \\
\bottomrule
\end{tabular}
\end{center}

Each active phase used one job (\texttt{numjobs=1}) on the reused 64\,GiB file
\texttt{/mnt/localssd/writeback\_workload.bin},
\texttt{psync}, \texttt{iodepth=1}, \texttt{direct=0},
\texttt{overwrite=1}, time-based rate pacing, \texttt{randrepeat=1}, and a
replicate seed of 1--3; \texttt{rate\_ignore\_thinktime=1}. No
\texttt{fsync}, \texttt{fdatasync}, or \texttt{end\_fsync} option was enabled.
fio emitted a Unix-epoch bandwidth log every 200\,ms and a JSON report for
each active phase. Exact plans were:

\begin{center}
\small
\begin{tabular}{lp{0.70\linewidth}}
\toprule
Family & Phase schedule, followed by 10\,s idle cooldown \\
\midrule
Steady & 60\,s active at low, mid, or high rate \\
Step & 20\,s low, 20\,s high, 20\,s low \\
Short burst & five cycles of 8\,s high and 4\,s idle \\
Long burst & three cycles of 15\,s high and 5\,s idle \\
\bottomrule
\end{tabular}
\end{center}

Before each trajectory, the runner preallocated the target only if absent,
called \texttt{sync}, and wrote 3 to \texttt{drop\_caches}. After the plan's
cooldown it validated the artifacts, called \texttt{sync}, and waited 5\,s.
Collection order was fixed (all sequential, then all random), not randomized;
the file and filesystem were reused without trim or device reconditioning.
The artifacts do not record ext4 journal mode, NVMe firmware/thermal or
garbage-collection state, CPU governor/turbo or runtime-frequency state,
I/O-scheduler/queue settings, background-service state, GCP zone/physical
host, or an explicit dirty-pages-below-threshold drain gate beyond blocking
\texttt{sync}.

\paragraph{Telemetry, clocks, and alignment.}
A monotonic-deadline sampler read \texttt{nr\_dirty},
\texttt{nr\_writeback}, \texttt{nr\_dirtied}, and \texttt{nr\_written} from
\texttt{/proc/vmstat}, plus cumulative I/O-PSI \texttt{some}/\texttt{full},
every 200\,ms. Level counters become MiB; positive-clamped page-counter and
PSI-total deltas are divided by the actual monotonic interval; the first
delta row is zero. The vmstat and PSI reads are sequential, not atomic. Samples carry
\texttt{time.time\_ns()} wall timestamps; fio and phase markers use the same
host's Unix clock. NTP adjustments were not archived. Across 8,745 samples,
adjacent gaps were 0.1988--0.2012\,s
and the five-row target separation was 0.9988--1.0012\,s.

No interpolation or regular-grid resampling is applied to vmstat/PSI. The
full sampler span, including startup and cooldown, enters window generation.
A window is rejected if any history-to-target gap exceeds 500\,ms; none was
rejected. fio log values are KiB/s divided by 1,024. Frozen preprocessing
initializes application bandwidth to zero for unmatched samples and uses the
nearest fio record within 350\,ms otherwise. This offline rule can select a
later timestamp: it does so at 429/2,010 test origins, with at most 305\,ms
offset. Consequently the current results do not prove strict online
availability of that feature. A backward-only alignment or removal ablation
requires full retraining on the unchanged split.

Trace capture enabled \texttt{balance\_dirty\_pages},
\texttt{bdi\_dirty\_ratelimit}, \texttt{global\_dirty\_state},
\texttt{writeback\_queue\_io}, \texttt{writeback\_start},
\texttt{writeback\_written}, \texttt{writeback\_wait}, and
\texttt{writeback\_pages\_written}, using \texttt{trace-cmd record --date}.
The ftrace clock, buffer sizing/overrun statistics, and an explicit lost-event
audit were not archived. Tracepoint counts are not used in dataset
preparation, regression features, targets, or reported regression metrics,
and no trajectory was filtered on a trace diagnostic.

\paragraph{Split and aggregation.}
The tracked split SHA-256 is:
\begin{center}
\scriptsize
\url{70f1357015171236e1fcb59a53169807cff6f69013302970dac68736bd7ba77c}
\end{center}
Training contains steady low/high, step replicates 1/3, and every short burst
(14 trajectories); validation contains steady mid and step replicate 2 for
both accesses (4); test contains long-burst replicates 1--3 for both accesses
(6). Short and long bursts reuse replicate seeds 1--3, so the holdout isolates
schedule duration/timing, not seed, access type, or offered rate. All valid
anchors use stride one. The feature scaler is fit to the flattened,
overlapping training windows and the target scaler to training targets only;
NRMSE divides each run's RMSE by the training-target SD (520.1596\,MiB), and
metrics are averaged over complete trajectories.

\begin{center}
\tiny
\setlength{\tabcolsep}{2.2pt}
\begin{tabular}{lcr@{\hspace{7pt}}lcr}
\toprule
Sequential run & Split & Windows & Random run & Split & Windows \\
\midrule
\texttt{steady\_seq\_low\_r1} & train & 332 & \texttt{steady\_rand\_low\_r1} & train & 332 \\
\texttt{steady\_seq\_mid\_r1} & val & 332 & \texttt{steady\_rand\_mid\_r1} & val & 332 \\
\texttt{steady\_seq\_high\_r1} & train & 336 & \texttt{steady\_rand\_high\_r1} & train & 332 \\
\texttt{step\_seq\_default\_r1} & train & 335 & \texttt{step\_rand\_default\_r1} & train & 335 \\
\texttt{step\_seq\_default\_r2} & val & 335 & \texttt{step\_rand\_default\_r2} & val & 335 \\
\texttt{step\_seq\_default\_r3} & train & 335 & \texttt{step\_rand\_default\_r3} & train & 335 \\
\texttt{bursty\_seq\_short\_r1} & train & 342 & \texttt{bursty\_rand\_short\_r1} & train & 337 \\
\texttt{bursty\_seq\_long\_r1} & test & 335 & \texttt{bursty\_rand\_long\_r1} & test & 335 \\
\texttt{bursty\_seq\_short\_r2} & train & 338 & \texttt{bursty\_rand\_short\_r2} & train & 337 \\
\texttt{bursty\_seq\_long\_r2} & test & 335 & \texttt{bursty\_rand\_long\_r2} & test & 335 \\
\texttt{bursty\_seq\_short\_r3} & train & 341 & \texttt{bursty\_rand\_short\_r3} & train & 338 \\
\texttt{bursty\_seq\_long\_r3} & test & 335 & \texttt{bursty\_rand\_long\_r3} & test & 335 \\
\bottomrule
\end{tabular}
\end{center}

For run $j$ with $n_j$ errors $e_{ji}=\widehat y_{ji}-y_{ji}$, we compute
\begin{align}
 \mathrm{MAE}_j &= n_j^{-1}\sum_i |e_{ji}|,\\
 \mathrm{NRMSE}_j &= \sqrt{n_j^{-1}\sum_i e_{ji}^2}/\sigma_{y,\mathrm{train}},\\
 R_j^2 &= 1-\frac{\sum_i e_{ji}^2}{\sum_i(y_{ji}-\bar y_j)^2}.
\end{align}
Each reported metric is the arithmetic mean of its six run values; for a
learned model this calculation is performed per seed before reporting the
seed mean and sample SD.

\section{Model configurations and state-space architectures}
\label{app:architectures}

All models consume the same standardized $T=25$ sequence $z_{1:T}\in
\mathbb{R}^{T\times7}$. Learned models use AdamW (learning rate $10^{-3}$,
weight decay $10^{-4}$), batch size 128, MSE loss, gradient-norm clipping at
1.0, at most 100 epochs, validation-NRMSE patience 10, and seeds 1--3.

\begin{center}
\scriptsize
\setlength{\tabcolsep}{3.5pt}
\begin{tabular}{lp{0.69\linewidth}r}
\toprule
Model & Exact base configuration & Params \\
\midrule
Persistence & Latest dirty-memory value & 0 \\
EWMA proxy & 3\,s EWMAs of dirtied/written rates; 1\,s mass-balance extrapolation & 0 \\
Ridge & Flattened $25\times7$ window; $\alpha\in\{10^{-4},10^{-2},1,100\}$; validation trajectory-macro NRMSE selected 100 & 176 \\
Kalman & Seven-state affine transition, ridge $10^{-4}$; identity observation; residual covariance and initialization below; five prediction steps & 154 \\
Linear SSM & Stable diagonal state 16 with direct latest-input feedthrough & 152 \\
MLP & Flattened 175 inputs, one GELU hidden layer of width 11, scalar head & 1,948 \\
GRU & One layer, hidden width 22, final-state scalar head & 2,069 \\
LSTM & One layer, hidden width 18, final-state scalar head & 1,963 \\
BiLSTM & One layer, width 12 per direction over the completed history window & 2,041 \\
Transformer & Width 14, 2 heads, FFN 28, 1 pre-norm layer, zero dropout, sinusoidal positions, causal mask & 1,877 \\
Compact SSM & Width 32, stable selective diagonal state 16 & 1,969 \\
Mamba-1 & Outer width 10; state 16, convolution 4, expansion 2 & 1,851 \\
\bottomrule
\end{tabular}
\end{center}

The Kalman fit uses transition residual covariance
$\Sigma=\operatorname{cov}(e)+10^{-5}I$, $Q=0.9\Sigma$, and
$R=0.1\Sigma+10^{-5}I$. Filtering initializes the state from the first
observation with $P_0=I$.

\paragraph{Stable linear SSM.}
For $h_t\in\mathbb{R}^{16}$,
\begin{align}
 a&=\exp[-\operatorname{softplus}(\theta)]\in(0,1)^{16},\\
 h_t&=a\odot h_{t-1}+Bz_t,\qquad h_0=0,\\
 \widehat y&=c^\top h_T+d^\top z_T+b.
\end{align}
The diagonal recurrence and readout are time- and input-independent; the last
term is direct feedthrough. The model is prefix-causal, streamable with 16
state values, and has 152 parameters.

\paragraph{Compact selective SSM.}
Let $p_t\in\mathbb{R}^{32}$, $h_t\in\mathbb{R}^{16}$, and
$\epsilon=10^{-4}$:
\begin{align}
 p_t &= \operatorname{SiLU}(W_pz_t+b_p),\quad
 \lambda=\operatorname{softplus}(\theta)+\epsilon,\\
 \delta_t&=\operatorname{softplus}(W_\delta p_t+b_\delta)+\epsilon,\quad
 a_t=\exp(-\delta_t\odot\lambda),\\
 u_t&=\tanh(W_up_t+b_u),\quad
 h_t=a_t\odot h_{t-1}+(1-a_t)\odot u_t,\\
 o_t&=p_t+W_oh_t+b_o,\quad
 \widehat y=w^\top\operatorname{LN}(o_T)+b.
\end{align}
The input selects a positive step for each state coordinate and the candidate
update; decay remains stable. This project-local, prefix-causal block is not
Mamba. It has 1,969 parameters and a 16-value recurrent state.

\paragraph{Official Mamba-1 wrapper.}
The pinned \texttt{mamba-ssm==2.3.2.post1} block uses an outer $7\!\to\!10$
projection, \texttt{d\_model=10}, \texttt{d\_state=16},
\texttt{d\_conv=4}, and \texttt{expand=2}, followed by an outer residual,
LayerNorm, and scalar head. The inner width is 20 and automatic
\texttt{dt\_rank} is 1. After a causal depthwise convolution, the input
selects $\delta_t$, $B_t$, and $C_t$; with
$A=-\exp(A_{\log})$, its selective recurrence per inner channel $d$ and state
coordinate $n$ is
\begin{align}
 h_{t,d,n} &= \exp(\delta_{t,d}A_{d,n})h_{t-1,d,n}
 +\delta_{t,d}B_{t,n}u_{t,d},\\
 s_{t,d} &= \left(\sum_n C_{t,n}h_{t,d,n}+D_du_{t,d}\right)
 \operatorname{SiLU}(g_{t,d}).
\end{align}
An output projection maps $s_t$ back to width 10 before the outer residual.
Thus \texttt{d\_state=16} means 16 states for each of 20 inner channels, not
one 16-vector. The recurrent and convolution caches have shapes
$20\!\times\!16$ and $20\!\times\!4$. The complete wrapper has 1,851
parameters. Its causal scan is prefix-causal; our frozen official
implementation requires the CUDA extension, which is an implementation
constraint rather than a property of Mamba generally.

\section{Parameter-scale robustness check}
\label{app:scale}

These variants were frozen by parameter count before their own outputs were
viewed; the fixed test collection had already been used for the base suite
(Appendix~\ref{app:chronology}). Values are mean NRMSE $\pm$ sample SD over
three seeds.

\begin{center}
\small
\begin{tabular}{lrrr}
\toprule
Family & Base & About 2$\times$ params & Change \\
\midrule
MLP & $0.3877\pm0.0094$ & $0.3995\pm0.0036$ & $+0.0118$ \\
GRU & $0.3613\pm0.0065$ & $0.3768\pm0.0170$ & $+0.0155$ \\
LSTM & $0.4018\pm0.0088$ & $0.3985\pm0.0111$ & $-0.0033$ \\
BiLSTM & $0.4132\pm0.0316$ & $0.4217\pm0.0169$ & $+0.0085$ \\
Linear SSM & $0.4575\pm0.0046$ & $0.4650\pm0.0075$ & $+0.0075$ \\
Transformer & $0.3831\pm0.0430$ & $0.3761\pm0.0021$ & $-0.0070$ \\
Compact SSM & $0.3738\pm0.0154$ & $0.3806\pm0.0185$ & $+0.0068$ \\
Mamba-1 & $0.3949\pm0.0124$ & $0.3934\pm0.0172$ & $-0.0015$ \\
\bottomrule
\end{tabular}
\end{center}

No larger variant beats the base GRU. Several SSM rows change width and state
together, so this is a parameter-scale robustness check, not a causal estimate
of state dimension.

\section{Held-out trajectories and uncertainty}
\label{app:trajectories}

\begin{figure*}[h]
  \centering
  \includegraphics[width=\textwidth]{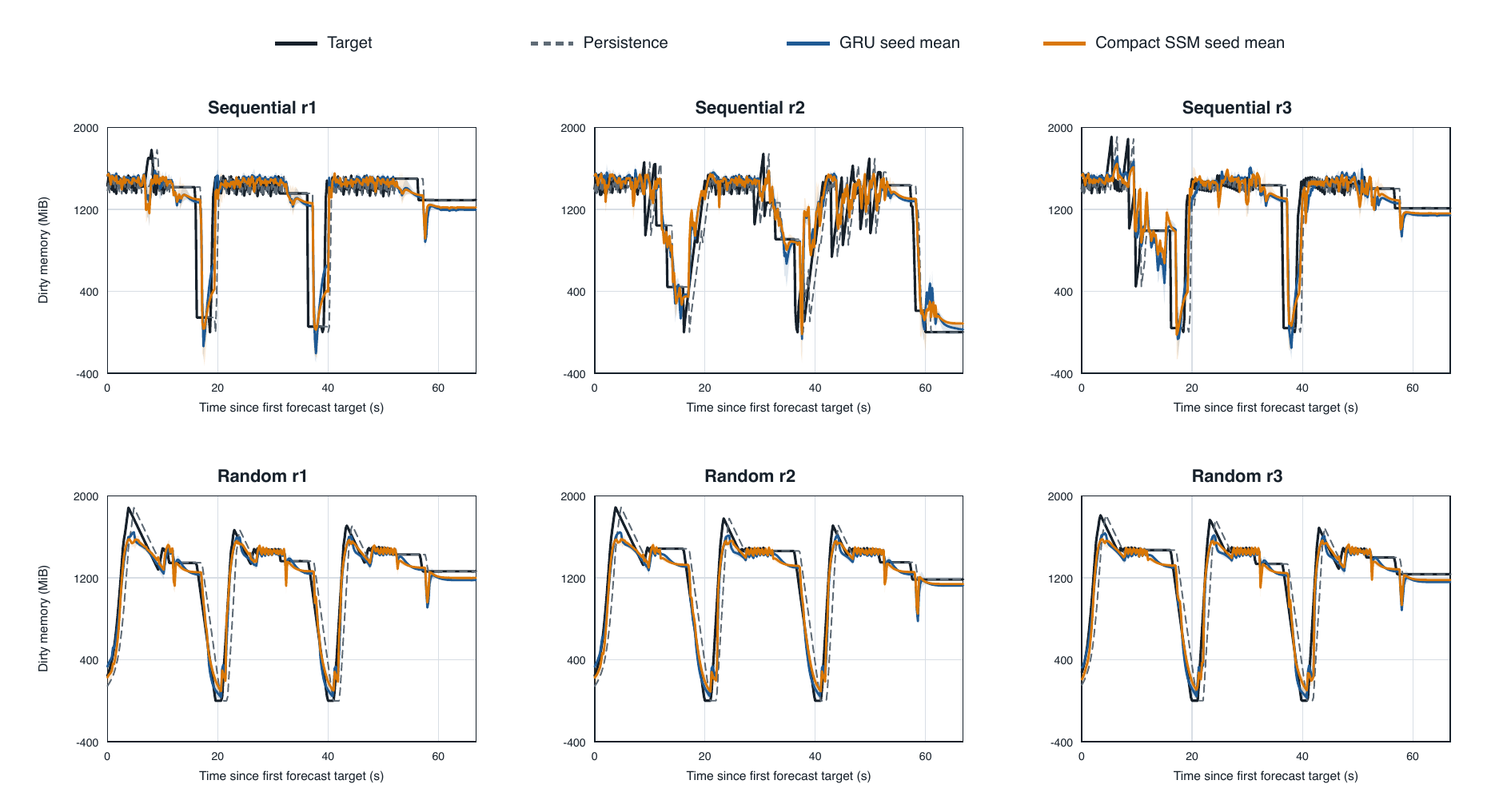}
  \caption{Offline rolling one-second-ahead evaluation on all six fixed test
  trajectories under the frozen nearest-timestamp alignment in
  Appendix~\ref{app:protocol}. Each forecast uses a 25-row history; black
  is target dirty memory, gray is persistence, colored curves are arithmetic
  means over three independently trained seeds, and ribbons are pointwise
  seed minima/maxima---not predictive or confidence intervals. Rows separate
  sequential and random fio access. No trajectory or interval was selected for
  display; headline metrics average seed-wise results rather than ensembles.}
  \label{fig:heldout-forecasts}
\end{figure*}

Table~\ref{tab:trajectory-results} treats each complete trajectory as one unit.
Intervals are two-sided 95\% Student-$t$ intervals over the six seed-averaged
run metrics. Such intervals conventionally assume approximately independent,
normally distributed trajectory values; here the six fixed runs comprise
three sequential and three random designs. We therefore use them as
conditional, small-sample descriptive error bars rather than population
guarantees.

\begin{table*}[h]
\caption{Per-trajectory NRMSE and MAE for the complete comparison suite. Learned-model
cells first average the three seed-specific metrics; intervals vary complete
trajectories, not overlapping windows.}
\label{tab:trajectory-results}
\input{generated_trajectory_results.tex}
\end{table*}

GRU-minus-compact-SSM paired NRMSE differences are negative on every run,
with mean $\GRUSSMNRMSEDiff$ and interval
$[\GRUSSMNRMSECILow, \GRUSSMNRMSECIHigh]$. The paired MAE interval
$[\GRUSSMMAECILow, \GRUSSMMAECIHigh]$\,MiB includes zero. Access mode is a
larger source of heterogeneity: GRU averages \GRUSeqNRMSE\ on sequential and
\GRURandNRMSE\ on random runs; compact SSM averages \SSMSeqNRMSE\ and
\SSMRandNRMSE, respectively.

\clearpage
\section{Experiment chronology}
\label{app:chronology}

All twelve base-size predictors are co-equal rows in the main reported
benchmark and use the identical frozen split, targets, aggregation, and
latency protocol. Execution nevertheless occurred in three stages. First came
persistence, ridge, Kalman, GRU, and compact SSM. After those test summaries
were viewed, EWMA, linear SSM, LSTM, Transformer, and Mamba-1 were frozen and
run without test-based hyperparameter search. MLP, BiLSTM, and the
approximately 2$\times$ variants followed; each variant was frozen by
parameter count before its own output was viewed. We therefore interpret the
complete base-size table as one unified descriptive comparison on an unchanged
test collection, not independent confirmation from a newly untouched test
set. No model or hyperparameter was changed in response to the trajectory-level
analysis added in this revision.

\section{Reproducibility and compute}

The project uses Python 3.12, a committed universal uv lock, PyTorch 2.11, and
complete-trajectory splits. The frozen split file has SHA-256:
\begin{center}
\small\url{70f1357015171236e1fcb59a53169807cff6f69013302970dac68736bd7ba77c}
\end{center}
The 48 retained learned fits took 357.7 aggregate seconds on one A100
(2.0--44.0\,s each), excluding environment setup and data collection. CPU
latencies use an Intel Xeon model 85 stepping 7 at 2.80\,GHz on the matched
\texttt{n2-standard-4} host. The repository includes exact workload plans,
preparation and runner commands, checkpoint verification, and benchmark code.
The repository and artifact-access instructions are currently private. Raw
traces, prepared arrays, and checkpoints are kept as separate checksummed
artifacts. The reproduction materials preserve upstream license notices.
Linux and fio use GPLv2 terms, PyTorch uses its BSD-style license, and the
official Mamba implementation is Apache-2.0.

\end{document}

%% file: generated_results.tex
\newcommand{\PersistenceLatencyMs}{0.008}
\newcommand{\RidgeLatencyMs}{0.007}
\newcommand{\KalmanLatencyMs}{0.146}
\newcommand{\KernelEWMALatencyMs}{0.151}
\newcommand{\LinearSSMLatencyMs}{0.354}
\newcommand{\MLPLatencyMs}{0.046}
\newcommand{\GRULatencyMs}{0.507}
\newcommand{\LSTMLatencyMs}{0.196}
\newcommand{\BiLSTMLatencyMs}{0.228}
\newcommand{\TransformerLatencyMs}{0.337}
\newcommand{\SSMLatencyMs}{1.744}

\newcommand{\GRUScheduledLatencyMs}{1.018}
\newcommand{\SSMScheduledLatencyMs}{2.176}

\newcommand{\GRUSSMNRMSEDiff}{-0.0125}
\newcommand{\GRUSSMNRMSECILow}{-0.0186}
\newcommand{\GRUSSMNRMSECIHigh}{-0.0064}
\newcommand{\GRUSSMMAEDiff}{0.11}
\newcommand{\GRUSSMMAECILow}{-4.91}
\newcommand{\GRUSSMMAECIHigh}{5.12}
\newcommand{\GRUSeqNRMSE}{0.4972}
\newcommand{\GRURandNRMSE}{0.2255}
\newcommand{\SSMSeqNRMSE}{0.5108}
\newcommand{\SSMRandNRMSE}{0.2367}

%% file: generated_trajectory_results.tex
\begin{center}
\scriptsize
\setlength{\tabcolsep}{2.7pt}
\textit{(a) NRMSE}\par\smallskip
\begin{tabular}{lrrrrrrl}
\toprule
Model & Seq 1 & Seq 2 & Seq 3 & Rand 1 & Rand 2 & Rand 3 & Mean [95\% t interval] \\
\midrule
Persistence & 0.6096 & 0.5606 & 0.6173 & 0.4875 & 0.4994 & 0.4949 & 0.5449 [0.4827, 0.6070] \\
Kernel-inspired EWMA & 0.6418 & 0.6028 & 0.6786 & 0.4905 & 0.5050 & 0.4953 & 0.5690 [0.4823, 0.6557] \\
Ridge & 0.5141 & 0.5463 & 0.5635 & 0.3280 & 0.3460 & 0.3354 & 0.4389 [0.3198, 0.5580] \\
Causal Kalman & 0.5478 & 0.5179 & 0.5759 & 0.3525 & 0.3651 & 0.3627 & 0.4536 [0.3443, 0.5630] \\
Linear SSM & 0.5528 & 0.5290 & 0.5946 & 0.3448 & 0.3648 & 0.3592 & 0.4575 [0.3388, 0.5762] \\
MLP & 0.4616 & 0.6062 & 0.5341 & 0.2313 & 0.2545 & 0.2389 & 0.3877 [0.2128, 0.5627] \\
GRU & 0.4864 & 0.5117 & 0.4934 & 0.2082 & 0.2399 & 0.2284 & 0.3613 [0.2045, 0.5181] \\
LSTM & 0.4607 & 0.5808 & 0.4907 & 0.2570 & 0.3285 & 0.2933 & 0.4018 [0.2678, 0.5358] \\
BiLSTM & 0.5114 & 0.5611 & 0.5853 & 0.2560 & 0.2939 & 0.2714 & 0.4132 [0.2505, 0.5759] \\
Causal Transformer & 0.5119 & 0.5726 & 0.5269 & 0.2201 & 0.2411 & 0.2258 & 0.3831 [0.2046, 0.5616] \\
Compact selective SSM & 0.5071 & 0.5161 & 0.5093 & 0.2214 & 0.2475 & 0.2412 & 0.3738 [0.2159, 0.5316] \\
Official Mamba-1 & 0.5258 & 0.4987 & 0.5329 & 0.2571 & 0.2802 & 0.2750 & 0.3949 [0.2514, 0.5385] \\
\bottomrule
\end{tabular}
\par\medskip
\textit{(b) MAE (MiB)}\par\smallskip
\begin{tabular}{lrrrrrrl}
\toprule
Model & Seq 1 & Seq 2 & Seq 3 & Rand 1 & Rand 2 & Rand 3 & Mean [95\% t interval] \\
\midrule
Persistence & 113.1 & 191.0 & 144.2 & 145.3 & 144.7 & 141.1 & 146.6 [120.3, 172.8] \\
Kernel-inspired EWMA & 176.3 & 236.8 & 212.0 & 163.0 & 167.2 & 159.5 & 185.8 [152.8, 218.8] \\
Ridge & 170.8 & 218.6 & 203.6 & 127.1 & 128.8 & 127.5 & 162.7 [119.4, 206.0] \\
Causal Kalman & 145.5 & 199.8 & 175.0 & 135.9 & 138.7 & 137.9 & 155.5 [128.0, 182.9] \\
Linear SSM & 151.4 & 201.5 & 183.6 & 131.4 & 135.1 & 134.4 & 156.2 [125.3, 187.2] \\
MLP & 144.0 & 230.6 & 176.1 & 89.1 & 98.0 & 90.2 & 138.0 [78.0, 198.0] \\
GRU & 140.4 & 187.4 & 157.0 & 84.8 & 93.0 & 88.0 & 125.1 [80.2, 170.0] \\
LSTM & 128.5 & 209.9 & 147.3 & 94.9 & 113.2 & 102.0 & 132.6 [88.3, 177.0] \\
BiLSTM & 170.6 & 218.6 & 199.9 & 104.9 & 118.0 & 108.8 & 153.5 [101.4, 205.5] \\
Causal Transformer & 149.9 & 206.2 & 160.1 & 86.6 & 95.5 & 88.7 & 131.2 [80.0, 182.3] \\
Compact selective SSM & 135.4 & 186.1 & 150.8 & 89.5 & 95.7 & 92.5 & 125.0 [83.8, 166.1] \\
Official Mamba-1 & 144.3 & 183.2 & 162.1 & 101.5 & 104.4 & 101.4 & 132.8 [95.5, 170.1] \\
\bottomrule
\end{tabular}
\end{center}